\documentclass[final]{agujournal2025}

\usepackage{url}
\usepackage{graphicx}

\usepackage{booktabs}
\usepackage{xcolor}

\let\citep\cite
\let\citealp\shortciteNP
\providecommand{\citet}{\citeA} % \citet is defined only in the class's [published] mode

\journalname{in preparation}

\begin{document}

\title{Automated Discovery and Optimization of Heliocentric Orbits for Space Weather Monitoring}

\authors{Enrico Camporeale\affil{1,2}, Alec J. Engell\affil{3}}
\affiliation{1}{School of Chemical and Physical Sciences, Queen Mary University of London, UK}
\affiliation{2}{University of Colorado, Boulder, CO, USA}
\affiliation{3}{NextGen Federal Systems}
\authoraddr{Enrico Camporeale\\enrico.camporeale@qmul.ac.uk}

%% Key Points: limit 140 characters each
\keypoints
  {We pose sub-L1 monitor design as an optimization problem and search 63 million full-ephemeris orbits with evolutionary algorithms}
  {The best orbit has half Earth's period and nearly stops relative to Earth at aphelion, sunward of Earth, for four months each year}
  {Four phased spacecraft are 99.5\% of the time in a space weather monitoring position, with 15.5 h median warning at 450 km/s vs 1 h at L1}{}{} % two empty groups: the class's \keypoints swallows the next two tokens

\maketitle

%% Structured abstract (AGU Advances): topic and importance; aims and findings; advance. Limit 250 words.
\begin{abstract}
In situ solar wind measurements at the Sun–Earth L1 point provide only tens of minutes of warning of potentially damaging geomagnetic disturbances. Measurements farther upstream could substantially extend this warning, but spacecraft orbiting inside 1 AU generally move faster than Earth, making sustained alignment with the Sun–Earth line difficult. Identifying orbital configurations that provide both long warning times and nearly continuous monitoring remains an open challenge.

We formulate this problem as the optimization of an objective that combines monitoring coverage and solar wind propagation lead time. Evolutionary algorithms explore approximately 63 million trajectories in a full-ephemeris dynamical model without prescribing Earth-resonant orbital families. Independent searches identify eccentric orbits with approximately half Earth's orbital period. An analytical explanation shows why these orbits are particularly advantageous: despite completing two revolutions per year, a spacecraft can remain nearly aligned with Earth for four consecutive months. A constellation of four appropriately phased spacecraft achieves 99.5\% geometric coverage when evaluated over observed solar wind speeds, with a median ballistic lead time of 15.5 hours at 450 km/s. Low-thrust transfer calculations and ten-year orbital simulations support the feasibility of deploying and maintaining the constellation under the adopted mission assumptions.

Virtual spacecraft measurements of four historical coronal mass ejections simulated with NOAA's operational heliospheric model yield warning times of 4.6–28.5 hours. However, the advantage of monitoring farther upstream depends on how solar wind structures evolve during propagation. Accounting for spatial decorrelation can substantially change the preferred orbital configuration, highlighting the need to consider measurement fidelity alongside warning time when designing future space weather missions.

\begin{plainlanguagesummary}
Eruptions on the Sun send clouds of magnetized gas toward Earth that can damage satellites and power grids. Today's warning comes from spacecraft about 1.5 million km sunward of Earth, which see a disturbance less than an hour before it arrives. A spacecraft much closer to the Sun would see it hours earlier, but such a spacecraft normally circles the Sun faster than Earth and drifts away from the line between them. We used search algorithms inspired by natural selection, which improve a population of candidate orbits over many generations, to explore about 63 million possible orbits and find those that spend long periods where the solar wind they sample will later reach Earth. The best orbit found goes around the Sun twice per year. At its outermost point it moves more slowly than Earth, so once a year it lingers in front of Earth for about four months. Four spacecraft on copies of this orbit, spaced in time, take turns so that one is almost always in the right place geometrically: 99.5\% of the time for typical solar-wind speeds, with typically 15 hours of warning in a simple model of solar-wind travel. Being in the right place does not guarantee that the measured solar wind matches what reaches Earth; we estimate how often a spacecraft is close enough for that. Each spacecraft could be a 225 kg satellite with an electric thruster, launched as a secondary passenger and using Venus's gravity on the way, and a small engine burn twice a year keeps the four in step for at least ten years.
\end{plainlanguagesummary}
\end{abstract}

%% =====================================================================
\section{Introduction}
\label{sec:intro}
%% =====================================================================

In-situ solar-wind and magnetic-field measurements at the Sun--Earth L1 point (ACE, Wind, DSCOVR and, since 10 June 2026, NOAA's operational SOLAR-1, formerly SWFO-L1) are the most reliable input to geomagnetic storm forecasts \citep{NOAA2026}. Because L1 lies only about 0.01 AU sunward of Earth, they give 15--60 min of warning \citep{Lugaz2025}. The north--south magnetic field carried by a coronal mass ejection (CME) and its sheath, which largely controls geoeffectiveness, cannot yet be predicted reliably from remote sensing, so this short in-situ warning is often the only dependable one, and it leaves operators of power grids and satellites little time to act. Warnings of several hours, long enough for protective measures, require in-situ measurements well upstream of L1.

Monitors farther upstream, ``sub-L1'' monitors, have recently been tested with spacecraft that crossed the Sun--Earth line. During the May 2024 superstorm, STEREO-A, 0.956 AU from the Sun and 12.6$^\circ$ west of Earth, observed the leading shock 2.57 h before it reached L1, and a forecast driven by its real-time data predicted the storm minimum to within 8\% \citep{Weiler2025}. Of 32 CMEs observed both by STEREO-A, then 0.01--0.06 AU upstream, and at L1, a quarter reached L1 first, which led \citet{Weiler2026} to recommend monitors closer to the Sun than 0.95 AU. From about 0.5 AU, Solar Orbiter data predicted CME arrival more than a day ahead \citep{Laker2024} and supported the first real-time predictions of geomagnetic indices from far upstream \citep{Davies2025}, and Parker Solar Probe measurements at 0.5 AU have been used to test CME magnetic-field models \citep{Palmerio2021}.

The difficulty in designing spacecraft orbits that are maximally efficient for space weather monitoring is that a ballistic spacecraft inside 1 AU orbits faster than Earth and quickly drifts past the Sun--Earth line, so a monitor cannot simply be parked upstream. The solutions proposed so far fall into four classes, which trade warning time, continuity and cost in different ways.

The most studied class uses distant retrograde orbits (DROs; \citealp{Henon1969}): heliocentric orbits with Earth's one-year period and a small eccentricity, which in the rotating frame appear to circle Earth once a year. A DRO is dynamically stable, so a spacecraft on it stays close to Earth year after year without propulsion. DROs underlie the Space Weather Diamond concept \citep{StCyr2000}, the Mission to Investigate Interplanetary Structures and Transients (MIIST) Small Explorer proposal, whose four spacecraft would reach about 0.04 AU sunward of L1 \citep{Lugaz2024}, ESA's HENON CubeSat \citep{Cicalo2025} and ESA's SHIELD study of nine spacecraft about 0.14 AU sunward of Earth \citep{Weiler2026}. \citet{Mostl2026} analyzed DRO geometry for forecasting and estimated that about six spacecraft at 0.86 AU would be needed for a 10$^\circ$ acceptance cone. The limitation is this closeness to Earth: because DROs stay near Earth's orbit, their greatest sunward distance from Earth, about 0.05--0.14 AU in these concepts, and hence the warning they add, is modest, and several spacecraft are needed so that one is always near the Sun--Earth line. How spacecraft would reach these orbits is left open in most of these studies.

A second class holds a single spacecraft sunward of L1 with a solar sail, which balances part of the Sun's gravity and creates an artificial equilibrium on the Sun--Earth line \citep{Eastwood2015}. A sail offers continuous presence from one spacecraft without propellant. The SWIFT concept combines one sailcraft with three spacecraft at L1 and would increase the warning by about a third \citep{AkhavanTafti2023,Johnson2024}, which corresponds to a position about 2 million km (0.013 AU) from Earth, against 1.5 million km for L1. With sail accelerations of about 0.1 mm/s$^2$, such equilibria cannot be placed much farther upstream \citep{Johnson2024}, so the gain in warning is limited by current sail technology rather than by orbital dynamics.

A third class accepts that spacecraft inside 1 AU drift past the line and compensates by using large constellations. Constellations on circular orbits inside Earth's, such as six spacecraft at 0.72~AU \citep{Ritter2015}, on phased elliptical orbits \citep{Shtofenmakher2024,Askianakis2024}, or at the Sun--Venus Lagrange points, as in the Seven Sisters concept \citep{Nykyri2023}, keep at least one spacecraft near the line at any time and, being closer to the Sun, offer long warning. Because each spacecraft crosses the line quickly and spends most of its orbit far from it, however, continuous coverage requires many spacecraft, most of which are not monitoring at any given time.

A fourth class uses orbits whose period is a simple fraction of Earth's year, so that the spacecraft's position relative to Earth repeats regularly; a 2:1 orbit, for example, goes around the Sun exactly twice per year. Such a ratio of periods is called a period commensurability, or loosely a resonance. \citet{West2026} examined prescribed families of interior Earth-resonant orbits (2:1, 3:2, 4:3), and found that four spacecraft on a 2:1 orbit cover a geometric region within $\pm5^\circ$ or $\pm12^\circ$ of the Sun--Earth line between 0.723 and 0.9 AU; how spacecraft would reach these orbits was left open.

In this paper we arrive at the same orbit family by a different route: an automatic search through about 63 million candidate orbits in which no orbit family is prescribed. Rather than choosing an orbit and then evaluating it, we set up the design as the optimization of an objective that encodes the two main requirements of a space weather monitor: warning time, which grows with the spacecraft's distance upstream of Earth, and continuity, the time the spacecraft spends where it samples solar wind that will later reach Earth. The candidate orbits are propagated with the real, eccentric and inclined planetary orbits. Furthermore, as part of a feasibility study, we simulate both the transfers that deliver the spacecraft and the corrections that keep them in place. The search thus independently recovers the family studied by \citet{West2026}, within a general search that makes no prior assumption about the orbit. We focus only on transients: corotating streams are better observed from near the L5 point, as planned for ESA's Vigil.

The paper is organized as follows. Section~\ref{sec:methods} defines, from the propagation of the solar wind, the region of space where a spacecraft samples transient plasma that will later reach Earth and a score that rewards both the time spent there and the warning gained, and describes the dynamical model and the evolutionary algorithms used to search for the highest-scoring orbits. Section~\ref{sec:orbits} reports what the search found: the orbit families and how they compare, the best orbit (a 2:1 orbit), and a simple analytical condition that explains why it performs so well. Section~\ref{sec:constraints} shows how the result changes with the propulsion available, with limits on the closest approach to the Sun and with planetary encounters. Because one spacecraft on the 2:1 orbit is in the target region only about a third of the time, Section~\ref{sec:constellation} designs a four-spacecraft constellation, choosing the positions of the spacecraft jointly with the low-thrust transfers that deliver them, and simulates ten years of operations to determine what it costs to keep the constellation in place. Section~\ref{sec:forecast} assesses the constellation's value for forecasting at observed solar-wind speeds, compares it with ESA's HENON mission and an L1 monitor evaluated with the same criteria, and replays real CMEs simulated with an operational heliospheric model. Section~\ref{sec:conclusions} summarizes the conclusions. Throughout the paper, launch and operations dates are illustrative rather than a proposed mission schedule.

%% =====================================================================
\section{Optimization Framework and Numerical Methods}
\label{sec:methods}
%% =====================================================================

\subsection{Monitoring Requirements and Objective Function}
\label{sec:requirements}
A monitoring orbit has to satisfy two competing requirements. The spacecraft must stay close to the path of plasma that will later reach Earth, so that it intercepts structures before they arrive, and it must be far enough upstream for the measurement to give useful warning. Moving sunward lengthens the propagation lead time but makes alignment with Earth harder to maintain, because orbits inside 1 AU move faster than Earth. To let a search resolve this trade-off without prejudging the orbit, we express it in two ingredients: a target region in space, derived from solar-wind propagation, and an objective that rewards both the time spent in the region and the warning gained there. We design for transients, such as CMEs and their shocks, which cause the strongest geomagnetic storms and travel outward approximately radially.

\begin{figure}
\centering
\includegraphics[width=\textwidth]{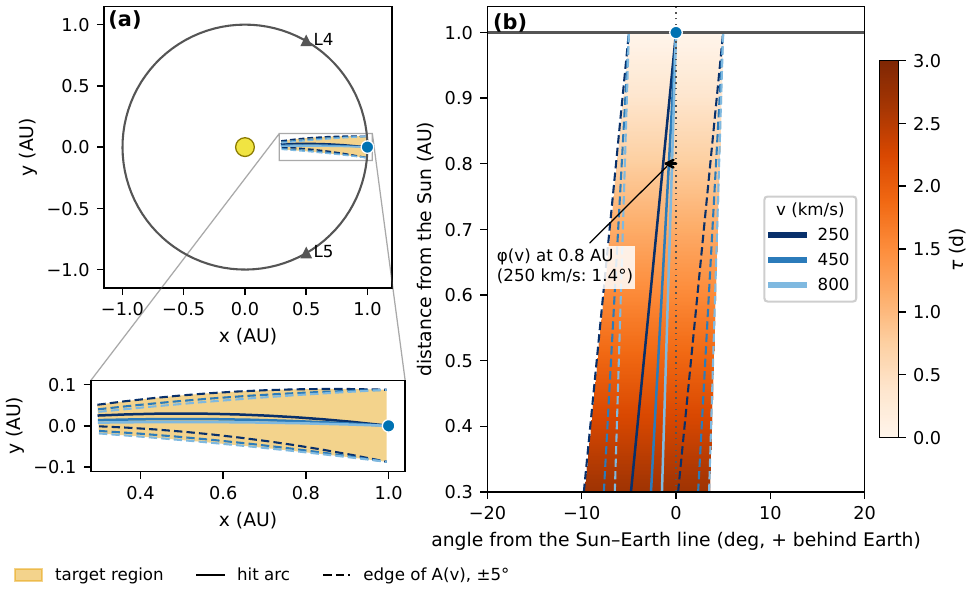}
\caption{The target region, where a spacecraft samples transient plasma that will reach Earth (union over 250--800~km/s, $h = \pm5^\circ$). (a) Sun--Earth rotating frame, Earth fixed at $x = 1$~AU and moving toward $+y$, with an enlargement of the region near Earth below. (b) Unrolled frame (angle from the Sun--Earth line seen from the Sun, positive behind Earth, against heliocentric distance), colored by the ballistic lead time at 450~km/s. Solid lines: hit arcs; dashed lines: edges of the single-speed regions $A(v)$ ($\pm5^\circ$); line color: speed (250, 450 and 800~km/s).}
\label{fig:regions}
\end{figure}

We use the heliocentric ecliptic J2000 frame and the Sun--Earth rotating frame, whose $x$ axis points from the Sun to Earth. Let $r$ and $r_E$ be the heliocentric distances of the spacecraft and Earth, and $\Delta r = r_E - r > 0$. We assume that plasma travels radially at constant speed $v$ and that Earth moves on a circular orbit at a constant angular velocity $\omega_E$. Plasma passing the spacecraft's distance reaches Earth's orbit after $\Delta r/v$, during which Earth advances, so plasma that will reach Earth must be sampled ahead of the Sun--Earth line by the angle
\begin{equation}
\phi(v) = \frac{\omega_E\,\Delta r}{v}.
\label{eq:aberration}
\end{equation}
For example, at 0.8~AU and 450~km/s, $\phi \approx 0.8^\circ$. For fixed $v$ these points, one per heliocentric distance, form the \emph{hit arc}. We define a spacecraft to be inside the single-speed region $A(v)$ when, seen from the Sun, it is within an angular distance $h = 5^\circ$ (sensitivity cases $2^\circ$ and $10^\circ$) of the hit arc, combining longitude and latitude; the tolerance accounts for the size of transient structures and deviations from radial propagation. Because the speed of an event is not known in advance, the searches used the union $A = \bigcup_{v \in [250,\,800]~\mathrm{km/s}} A(v)$, the \emph{target region} (Figure~\ref{fig:regions}), restricted to $r \ge 0.3$~AU. The hit arcs nearly coincide near Earth and spread toward the Sun, lying 1.5--4.8$^\circ$ ahead of the line at 0.3~AU.

\textbf{Single-orbit objective.} The search needs a single score per trajectory that rewards both continuity and warning. A trajectory is scored by its average lead time over a horizon $T$ (5 years for all scores reported here), counted as zero outside the target region:
\begin{equation}
U = \frac{1}{T}\int_0^T \tau(t)\,\chi(t)\,dt = F\,\bar\tau \quad [\mathrm{d}],
\label{eq:score}
\end{equation}
where $\tau = \Delta r/v_0$ is the radial travel time at the reference speed $v_0 = 450$~km/s, $\chi$ is 1 inside the target region and 0 outside, $F$ is the fraction of time inside, and $\bar\tau$ is the mean lead while inside. The score expresses the key trade-off: closer to the Sun the lead is longer, but the spacecraft moves faster relative to Earth and spends less time in the region. An orbit inside the region a third of the time with a mean lead of 0.78~d, for example, scores about 0.26~d.

\textbf{Smoothed score for the search.} Most candidate orbits never enter the narrow target region, so their score is exactly zero and gives a search algorithm no indication of which way to move. During the search only, the indicator $\chi$ is therefore replaced by a smooth step that rises from 0 to 1 across the region boundary, over about 1$^\circ$ in angle and 0.005~AU in distance, plus a small, capped term that ranks candidates that remain outside the region. All final scores reported in this paper use the exact indicator.

The single-orbit score drives the search for orbits (Sections~\ref{sec:orbits} and \ref{sec:constraints}). Once the best orbit is known, several copies of it form a constellation; the metrics used to select and evaluate the constellation are introduced in Sections~\ref{sec:constellation} and \ref{sec:forecast}.

\subsection{Orbital Dynamics}
\label{sec:dynamics}
Trajectories are integrated in a heliocentric model that includes the gravity of the Sun, Earth, the Moon, Venus, Mercury, Mars, Jupiter and Saturn, with planetary positions from the JPL DE440 ephemeris \citep{Park2021}. The model therefore contains the actual eccentric and inclined planetary orbits at each epoch, rather than the circular orbits of the restricted three-body problem used in most earlier studies. The propagator, written in JAX \citep{Bradbury2018} with an adaptive eighth-order integrator \citep{Kidger2021}, propagates tens of thousands of trajectories at once on graphics processors and provides exact derivatives of each trajectory with respect to its initial state by automatic differentiation. Trajectories that come within 100~km of Earth's surface, 50~km of the Moon's, 300~km of Venus's or 200~km of Mercury's, or closer to the Sun than 0.25~AU, are rejected. This deliberately permissive solar limit, close to Solar Orbiter's perihelion \citep{Muller2020}, lets the search show what is gained by approaching the Sun; the cost of stricter limits is quantified in Section~\ref{sec:constraints}. Solar radiation pressure is modeled with the cannonball model, which treats the spacecraft as a sphere of uniform reflectivity, so that the acceleration is
\begin{equation}
\mathbf{a}_\mathrm{SRP} = C_R\,\frac{\Phi_\odot}{c}\,\frac{A}{m}\left(\frac{1~\mathrm{AU}}{r}\right)^2\hat{\mathbf{r}},
\label{eq:srp}
\end{equation}
where $\Phi_\odot = 1361$~W/m$^2$ is the solar irradiance at 1~AU, $c$ the speed of light, $A/m$ the ratio of sunlit area to mass (0.01~m$^2$/kg; up to 0.06~m$^2$/kg in sensitivity tests), $C_R = 1.3$ the reflectivity coefficient and $\hat{\mathbf{r}}$ the unit vector away from the Sun \citep{Montenbruck2000}. At 0.01~m$^2$/kg this acceleration is about $10^{-5}$ of the Sun's gravity. It is omitted from the orbit search and included in all simulations of operations. Integration settings and the validation of the propagator are described in Text S1.

\subsection{Evolutionary Optimization}
\label{sec:search}
The search looks for the initial conditions that maximize $U$: an epoch in the illustrative window 2031--2036 and a heliocentric position and velocity, seven numbers in all. No orbit family is prescribed. Standard gradient-based optimizers, which climb from a starting guess in the direction of steepest improvement, are poorly suited to this problem. Most initial states never reach the target region, so $U$ and its gradient are zero; $U$ jumps when a trajectory enters the region or meets a planet; each commensurability and each phase relative to Earth forms a separate peak, so a local method finds only the peak nearest its starting guess; and near planetary flybys $U$ varies too rapidly for local gradients to carry information.

We therefore use evolutionary algorithms, which mimic natural selection. A population of candidate orbits is propagated and scored, the better candidates are kept, new candidates are generated from them by random variation, and the process is repeated over many generations. Because a population samples many regions of the search space at once, these methods can find separate peaks, and because the candidates are independent, whole populations can be propagated in parallel. The search has to solve three different problems, and we use a different algorithm for each.

\emph{Finding the best orbit.} CMA-ES, the covariance matrix adaptation evolution strategy \citep{Hansen2016}, draws each generation of candidates from a multivariate normal distribution, moves the distribution toward the best candidates and stretches it along directions that have produced improvements. It thereby learns which combinations of variables matter, for example the epoch and the initial longitude, which together set the spacecraft's phase relative to Earth.

\emph{Finding different orbit families.} Repeated CMA-ES runs tend to converge on the same family. With \emph{family deflation}, each new round is penalized for returning to a family already found, described by its period ratio, eccentricity and numbers of planetary encounters, so that successive rounds find the best orbit of a different family. Six rounds rank the families.

\emph{Mapping trade-offs.} MAP-Elites \citep{Mouret2015} seeks not a single best orbit but the best orbit of each kind. The kinds are cells of a grid of properties that matter for mission design, chosen in advance: for example, the numbers of Venus and Mercury flybys, the aphelion distance, or the velocity change needed to reach the orbit from Earth escape. Each cell keeps the best orbit found with those properties, so the filled grid shows how the best attainable score depends on each constraint (Section~\ref{sec:constraints}).

Initial populations combine random states with physically motivated seeds, such as states just after a close pass of Venus or Mercury, near their Lagrange points, or on orbits commensurate with them, so that orbits shaped by planetary encounters are represented. The campaign comprised about 63 million trajectories (Table~S1); the settings of each algorithm and the random seeds are given in Text S2. The best orbits were finally refined by local gradient ascent, using the exact derivatives of the trajectory. Agreement between independent searches with different algorithms and starting populations is the main evidence that the preferred family is not an artefact of one method.

\subsection{From Orbit to Mission: Transfers, Constellation and Phase-Keeping}
\label{sec:mission-methods}
Finding an orbit that scores well is only the first step: a mission needs spacecraft that can reach the orbit, enough of them to monitor continuously, and a way to keep them in place. Once the search had identified the best orbit, we therefore addressed three further questions for that orbit.

\emph{Reaching the orbit.} Each spacecraft is assumed to be launched as a secondary passenger on a rocket that leaves Earth's gravity (an escape rideshare), which provides up to 1~km/s of excess speed in a selectable direction. The spacecraft then uses a Hall-effect electric thruster (60~mN at 1~AU, specific impulse 1800~s), whose low thrust is offset by a propellant efficiency about six times that of a chemical engine. The transfer route includes one close, unpowered pass of Venus, chosen because it is cheaper than a direct transfer: Venus's gravity changes the spacecraft's velocity at no propellant cost (a gravity assist); this flyby belongs to the transfer only and is unrelated to the target orbit or to how it was found. Unlike the orbit search, the transfer problem is smooth, and it is solved with a gradient-based optimizer that maximizes the mass delivered to the target orbit before operations begin \citep{Sims1999}. The optimizer represents the thrust as a sequence of short impulses; each final transfer was therefore recomputed with the thrust applied continuously, as a real electric thruster operates, in the full-ephemeris model (Text S4).

\emph{Building a constellation.} This step and the next were carried out for the best orbit only. Constellation members are copies of the best orbit shifted in phase: a copy with shift $s$ follows the same path $s$ days later. Because the orbit's geometry relative to Earth repeats every year, shifts between 0 and 360 days cover all possible positions; sampled every 5 days, they give 72 candidate copies. For each copy we computed a transfer, and we then evaluated every set of four copies by its coverage of the target region and by the lowest arrival mass among its members (Section~\ref{sec:selection}).

\emph{Keeping it in place.} Planetary perturbations slowly change the angle from the Sun--Earth line at which each spacecraft passes aphelion, which we call its phase. Phase-keeping, analogous to the east--west station-keeping of geostationary satellites \citep{Soop1994}, corrects only this quantity: once per orbit, at perihelion, a small burn along the direction of motion slightly changes the orbital period so that, about four years later, the aphelion returns to its target position. The burn is re-planned at every perihelion from the measured position of the spacecraft. A real spacecraft's position is known only approximately, its burns are imperfect and the forces on it are not exactly modeled, so we tested whether phase-keeping still works, and what it costs, with a Monte Carlo analysis: ten years of operations were simulated 128 times for each spacecraft, each time with different random errors in navigation and burn execution and with radiation pressure 10\% stronger than assumed when planning the burns. The spread of the results gives the expected and the worst-case propellant cost. The burn-planning method, the error model, an alternative station-keeping strategy and stress tests with larger errors are described in Text S6.

%% =====================================================================
\section{Results of the Search: Orbit Families and the Best Orbit}
\label{sec:orbits}
%% =====================================================================

After early exploratory searches, three main searches were run with the methods of Section~\ref{sec:search}: a family-deflation search, which ranks qualitatively different orbit families; a MAP-Elites search organized by the number of planetary flybys and the aphelion distance; and a MAP-Elites search organized by the cost of reaching the orbit, about 63 million trajectories in all (Table~S1). This section reports what they found: the orbit families and how they compare (Section~\ref{sec:families}), the best orbit (Section~\ref{sec:best}), and why it performs so well (Section~\ref{sec:physics}).

\subsection{Orbit Families}
\label{sec:families}
\begin{figure}
\centering
\includegraphics[width=\textwidth,height=0.78\textheight,keepaspectratio]{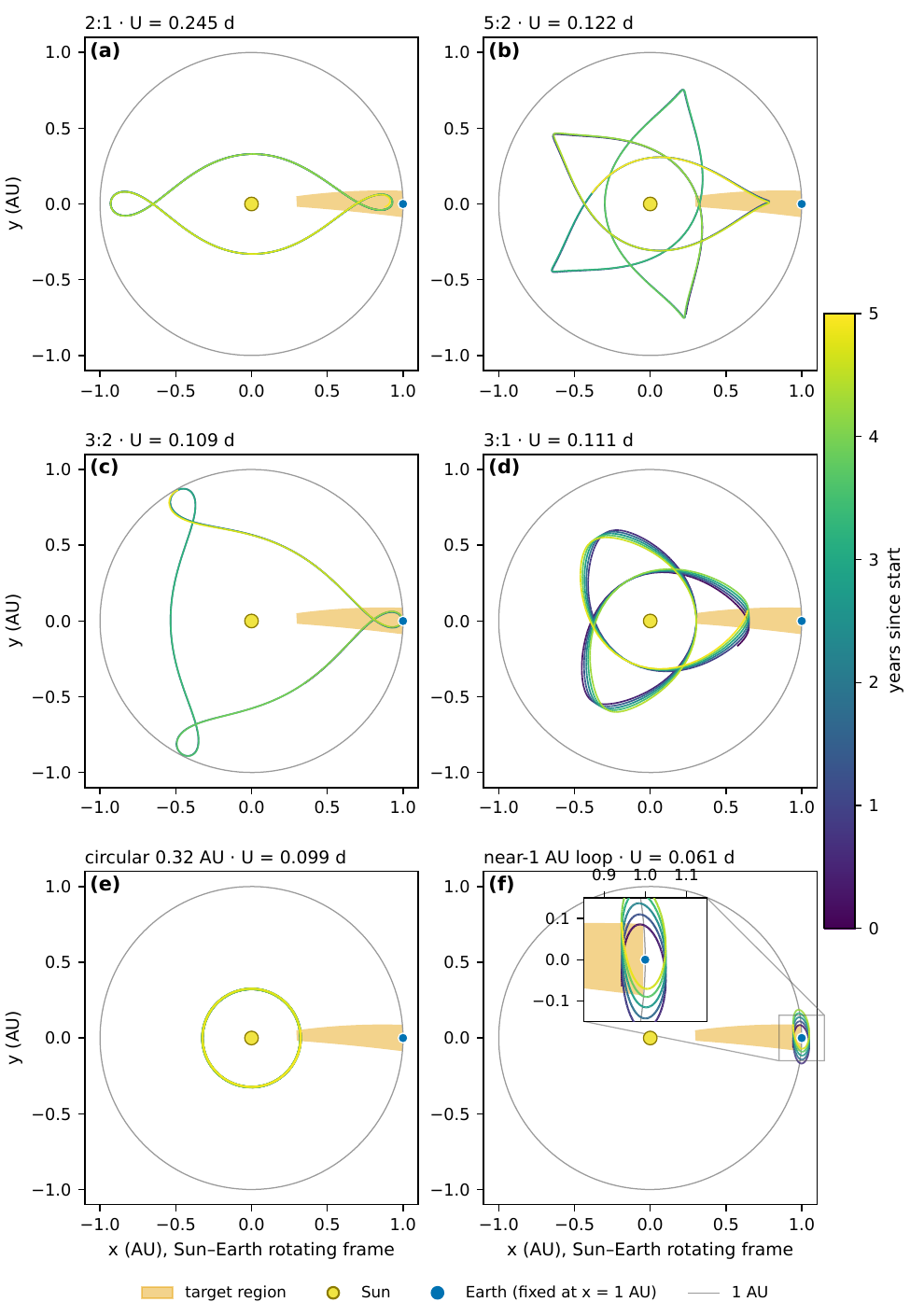}
\caption{Best orbit of each of the six families found by the family-deflation search, in the Sun--Earth rotating frame (Earth fixed at $x = 1$~AU) over 5 years, with the target region shaded and the family's score $U$ in each title. (a) 2:1, (b) 5:2, (c) 3:2, (d) 3:1, (e) circular orbit at 0.32~AU, (f) near-1~AU loop (quasi-satellite and DRO family; enlarged inset). Their properties are given in Table~\ref{tab:families}.}
\label{fig:families}
\end{figure}

Figure~\ref{fig:families} shows the best orbit of each of the six families ranked by the family-deflation search, in the Sun--Earth rotating frame, and Table~\ref{tab:families} lists their properties and scores. In this frame Earth is fixed, so an orbit that stays near the target region appears as a track that lingers in the shaded wedge. The ranking is clear: the 2:1 family scores 0.245~d, twice as much as any other family, because it is in the target region a third of the time with a mean lead of about 18~h. Each competitor fails on one side of the trade-off of Section~\ref{sec:requirements}. The 3:1 orbit and the circular orbit at 0.32~AU are close to the Sun and give long warning (1.5 and 2.6~d), but they move quickly relative to Earth and are in the region only 7\% and 4\% of the time. The near-1~AU loops, the family that includes DROs and quasi-satellite orbits, are in the region almost as often as the 2:1 orbit (29\%) but give only 0.21~d (5~h) of lead. The 3:2 orbit stays far from the Sun and gives short lead, and the 5:2 orbit, although it also lingers at aphelion, returns to the Sun--Earth line only every two years. For these orbits the ranking is the same at angular tolerances of $\pm2^\circ$ and $\pm10^\circ$.

\begin{table}
\caption{Best orbit of each family found by the family-deflation search (5-year horizon; target region with $h = \pm5^\circ$, and with $\pm2^\circ$ and $\pm10^\circ$ in the last column). $P/P_E$: period in Earth years. Time in region and mean lead (at 450~km/s, while in the region) give the score $U = F\bar\tau$. The column Min.~$N$ gives the minimum number of spacecraft that could cover the region continuously, $1/F$ rounded up. The 2:1 entry is the family-deflation winner; the refined best orbit O2 scores 0.260~d (Section~\ref{sec:best}).}
\label{tab:families}
\centering
\small
\setlength{\tabcolsep}{4pt}
\begin{tabular}{lcccccccc}
\toprule
Family & $P/P_E$ & $e$ & $q$--$Q$ (AU) & Time in & Mean lead & Min. & \multicolumn{2}{c}{$U$ (d)} \\
 & & & & region & $\bar\tau$ (d) & $N$ & $h = \pm5^\circ$ & $\pm2^\circ$ / $\pm10^\circ$ \\
\midrule
2:1 & 0.499 & 0.48 & 0.33--0.93 & 33.6\% & 0.73 & 3 & \textbf{0.245} & 0.118 / 0.288 \\
5:2 & 0.400 & 0.45 & 0.30--0.79 & 11.9\% & 1.03 & 9 & 0.122 & 0.080 / 0.172 \\
3:1 & 0.331 & 0.36 & 0.30--0.65 & 7.4\% & 1.49 & 14 & 0.111 & 0.057 / 0.188 \\
3:2 & 0.666 & 0.30 & 0.53--0.99 & 25.7\% & 0.42 & 4 & 0.109 & 0.052 / 0.137 \\
Circular, 0.32 AU & 0.185 & 0.01 & 0.32--0.33 & 3.8\% & 2.60 & 27 & 0.099 & 0.052 / 0.177 \\
Near-1 AU loop & 0.996 & 0.05 & 0.94--1.05 & 28.8\% & 0.21 & 4 & 0.061 & 0.024 / 0.086 \\
\bottomrule
\end{tabular}
\end{table}

\begin{figure}
\centering
\includegraphics[width=\textwidth,height=0.74\textheight,keepaspectratio]{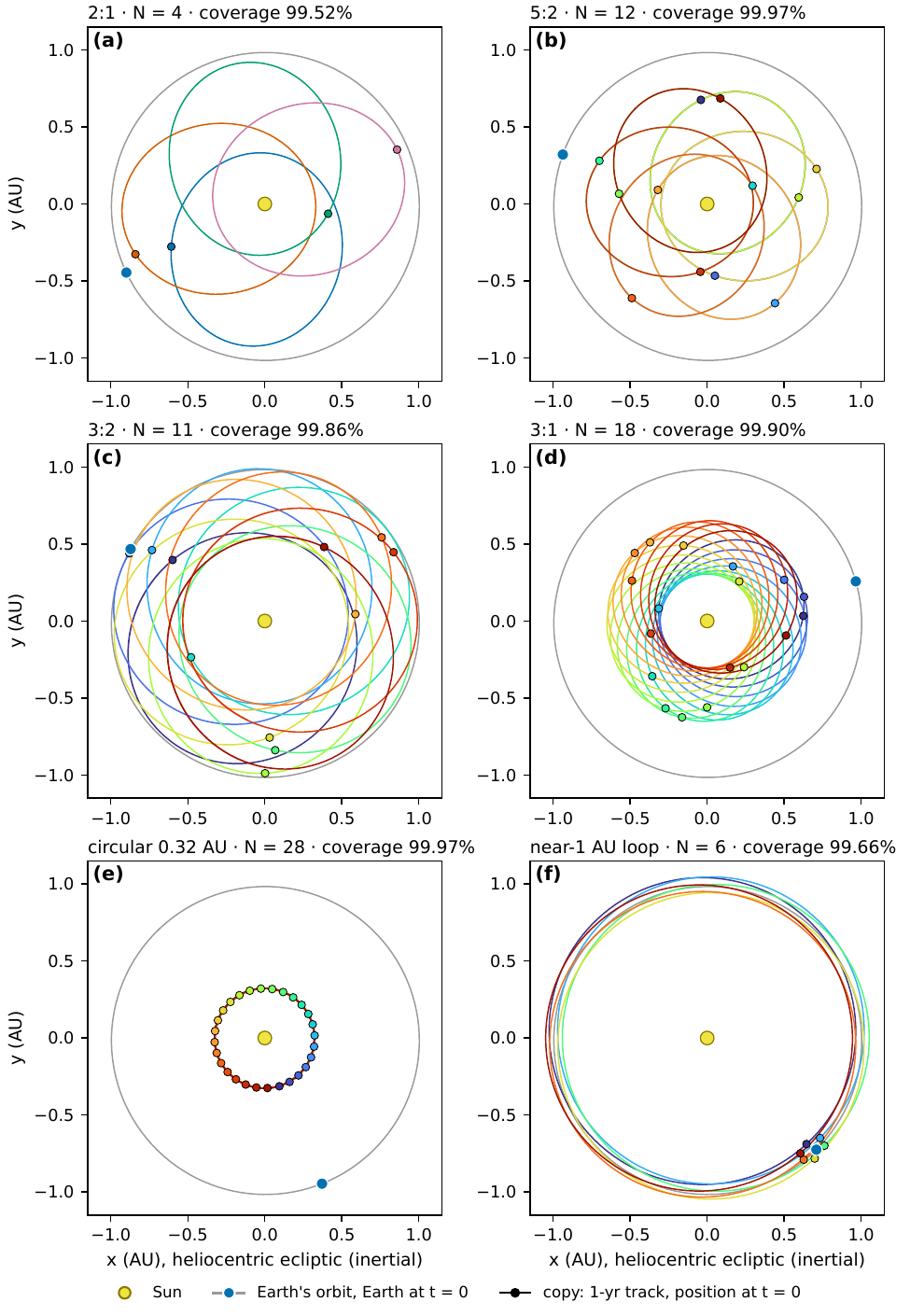}
\caption{Constellations that each family would need, in the inertial heliocentric ecliptic frame: one-year tracks of the phase-shifted copies of each family's best orbit (one color per copy, dots at the start of the window), with Earth's orbit and Earth's position at the start (blue). Each title gives $N$, the smallest number of evenly spaced copies that keeps a copy in the target region at least 99\% of four years in the full dynamical model, and the coverage achieved. Panel (a) shows the adopted 2:1 design, whose four phases were chosen jointly with the transfers (Section~\ref{sec:selection}); evenly spaced copies of the 2:1 orbit would need five. Each window starts at the family's own epoch (2:1: 2035-04-17), so Earth's position differs between panels. Panels as in Figure~\ref{fig:families}.}
\label{fig:familyconst}
\end{figure}

Because no single orbit is in the target region all the time, the practical comparison is between constellations. A constellation of $N$ copies of an orbit can cover the region at most $N$ times as often as one copy, so at least $1/F$ copies are needed for continuous coverage: 3 for the 2:1 orbit, 4 for the near-1~AU loop and the 3:2 orbit, 9 for the 5:2 orbit, 14 for the 3:1 orbit and 27 for the circular orbit at 0.32~AU (Table~\ref{tab:families}). These are lower bounds, reached only if the copies hand over perfectly. Figure~\ref{fig:familyconst} shows, in the inertial frame, the constellations of phase-shifted copies that each family would need to keep the target region covered at least 99\% of four years in the full dynamical model. With evenly spaced copies, this takes 5 copies of the 2:1 orbit, 6 of the near-1~AU loop, 11 of the 3:2 orbit, 12 of the 5:2 orbit, 18 of the 3:1 orbit and 28 of the circular orbit. Choosing the phases of the copies individually rather than spacing them evenly can reduce these numbers; for the 2:1 orbit it brings them down to four, as in the constellation designed in Section~\ref{sec:selection} and shown in Figure~\ref{fig:familyconst}a.

\subsection{The Highest-Scoring Orbit}
\label{sec:best}
\begin{figure}
\centering
\includegraphics[width=\textwidth]{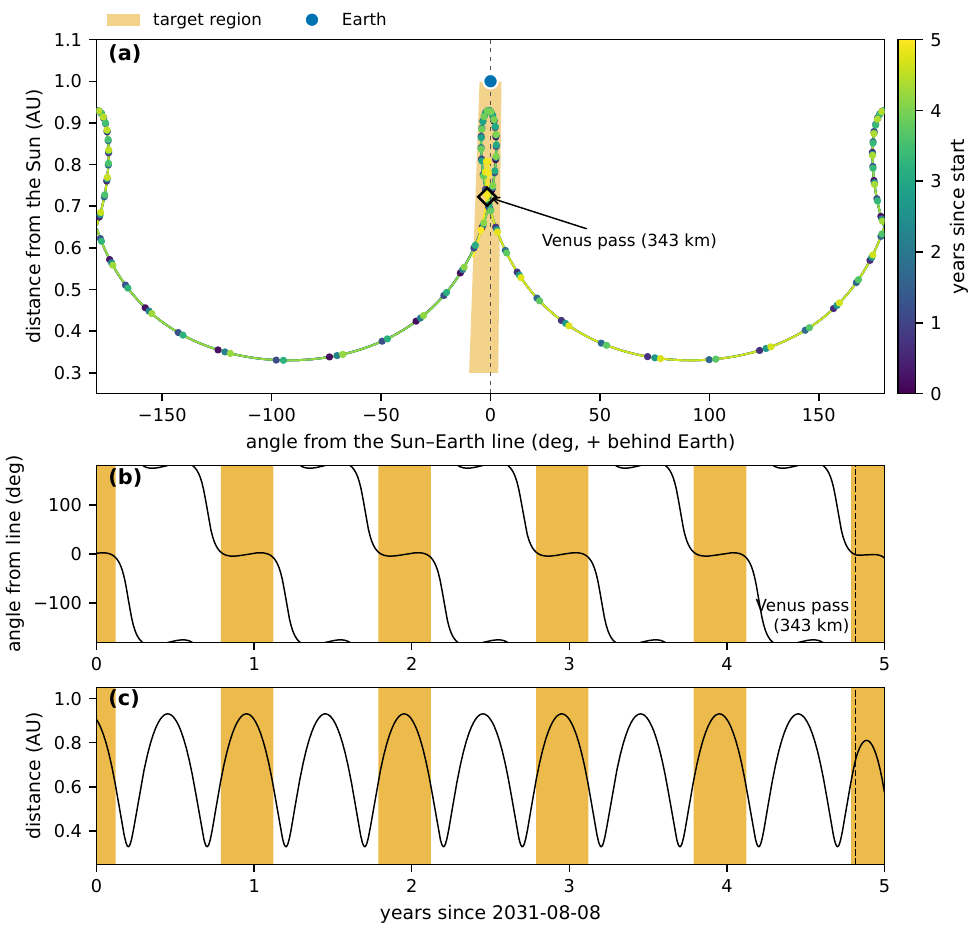}
\caption{The highest-scoring orbit identified, O2 ($e = 0.48$, $q = 0.33$~AU, $Q = 0.93$~AU), over 5 years. (a) Track seen from the Sun, as angle from the Sun--Earth line against distance from the Sun, with dots every 10~d colored by time; the narrow loop near $0^\circ$ between 0.6 and 0.93~AU is the slow aphelion arc, where the spacecraft monitors. (b) Angle from the Sun--Earth line and (c) distance from the Sun against time, with the intervals in the target region shaded: once a year the angle stays near $0^\circ$ for about four months while the distance rises to aphelion and falls back. The diamond and dashed lines mark the single close Venus pass in year 4.8.}
\label{fig:best}
\end{figure}

Within the 2:1 family, the MAP-Elites searches found orbits that score slightly higher than the family-deflation winner. The highest-scoring orbit identified, which we call O2 after its label among the reference orbits of Table~S2, has eccentricity $e = 0.48$, perihelion $q = 0.33$~AU, aphelion $Q = 0.93$~AU and ecliptic latitude within $\pm0.30^\circ$ (Figure~\ref{fig:best}, Movie~S2). Figure~\ref{fig:best} shows how it monitors. Once a year, its angle from the Sun--Earth line stays within a few degrees for about four months (panel b), while its distance from the Sun rises from about 0.6~AU to aphelion at 0.93~AU and falls back (panel c); seen from the Sun, the spacecraft slides outward and inward along the Sun--Earth line, which appears as the narrow loop near $0^\circ$ in panel (a). Over 5 years O2 scores $U = 0.260$~d: it is in the target region 34\% of the time, in one block of about 123 days each year, with a mean lead of 0.78~d (19~h) at 450~km/s. 

O2 was obtained by gradient refinement of O3, the best orbit found without planetary flybys ($U = 0.252$~d; Table~S2). Refinement raised the score by about 3\% through a fortuitous close Venus encounter in the fifth year, near the end of the scoring horizon (Figure~\ref{fig:best}). The encounter does not recur when radiation pressure is included, and a constellation built on O3 has effectively the same members, transfer masses, coverage and keeping cost (Text S3, Table~S5).

\subsection{Why a 2:1 Orbit: Stalling at Aphelion}
\label{sec:physics}
Why an orbit with half Earth's period, and hence twice its mean angular speed, should stay near the Sun--Earth line for about four months of each year is not obvious. The target region is about 10$^\circ$ wide as seen from the Sun, so a spacecraft sweeping through it at a steady rate relative to Earth spends only about 10/360 of its time inside; orbits reachable by direct launch without onboard propulsion spend at most 1.2--2.1\% of ten years there (Text S3). Long dwell requires the motion relative to Earth to nearly stop near the Sun--Earth line.

In the rotating frame, a spacecraft's angle from the Sun--Earth line changes at the rate $\dot\theta - \omega_E$, where $\dot\theta$ and $\omega_E$ are the heliocentric angular speeds of the spacecraft and Earth, respectively. On an eccentric interior orbit $\dot\theta$ is smallest at aphelion. Because the radial velocity is zero at aphelion, if $\dot\theta$ equals $\omega_E$ there the spacecraft \emph{stalls}: it is instantaneously stationary in the rotating frame. If it is smaller, the spacecraft reverses its relative angular motion near aphelion, tracing a small loop. With distances in AU and time in years, $\mu_\odot = 4\pi^2$ and $\omega_E = 2\pi = \sqrt{\mu_\odot}$, and conservation of angular momentum gives
\begin{equation}
\dot\theta_a = \frac{\sqrt{\mu_\odot\,a(1-e^2)}}{Q^2} = \frac{\sqrt{\mu_\odot\,Q(1-e)}}{Q^2} = \omega_E\sqrt{\frac{1-e}{Q^3}},
\end{equation}
using $a(1-e^2) = Q(1-e)$. Setting $\dot\theta_a = \omega_E$ gives the stall condition
\begin{equation}
1 - e = Q^3 .
\label{eq:hover}
\end{equation}
Orbits with $1-e < Q^3$ linger with a small loop; orbits with $1-e > Q^3$ sweep through without stopping.

\begin{figure}
\centering
\includegraphics[width=\textwidth]{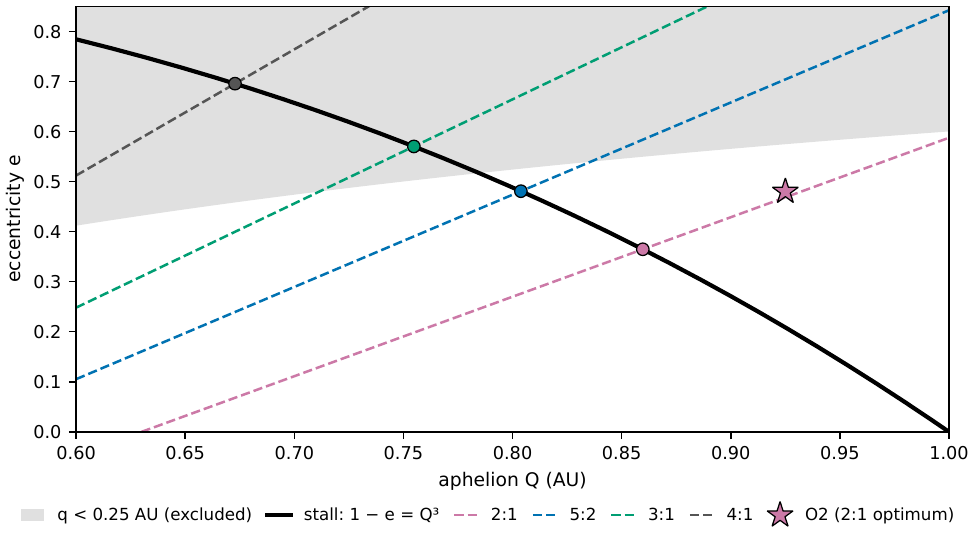}
\caption{The stall condition $1 - e = Q^3$ (black) in the aphelion--eccentricity plane, with the 2:1, 5:2, 3:1 and 4:1 commensurabilities (dashed), their stalling solutions (circles), the region excluded by the 0.25~AU perihelion limit (grey) and the highest-scoring orbit O2 (star). Above and to the right of the black curve ($1 - e < Q^3$) a spacecraft reverses its motion relative to Earth near aphelion and traces a small loop; O2 lies in this region on the 2:1 line, beyond the stalling solution, because the loop lengthens the time spent in the target region (Section~\ref{sec:physics}). The stalling orbits are shown in Figure~S1.}
\label{fig:stall}
\end{figure}

The stall condition alone does not keep the slow arc in place, because the spacecraft and Earth drift apart between aphelia. This is where the commensurability enters. An orbit near the $p{:}q$ commensurability with Earth completes $p$ revolutions while Earth completes $q$, so by Kepler's third law its semi-major axis is $a = (q/p)^{2/3}$~AU, and its geometry relative to the Sun--Earth line repeats every $q$ years; a 2:1 orbit has a period of half a year and $a = 0.63$~AU. Combined with a $k{:}1$ commensurability, which fixes $a = k^{-2/3}$, Equation~\ref{eq:hover} with $Q = a(1+e)$ has one solution per commensurability (Figure~\ref{fig:stall}; Table~S3), and with a suitable phase the slow arc lies on the Sun--Earth line once per year. For 2:1 the solution is $Q = 0.860$~AU, $e = 0.36$, $q = 0.40$~AU, with 13.0~h of lead at aphelion at 450~km/s. Higher commensurabilities place the slow arc closer to the Sun and give longer lead (22.6~h for 3:1, 30.2~h for 4:1), but require perihelia of 0.21 and 0.12~AU, below the 0.25~AU limit. Among the interior integer $k{:}1$ commensurabilities considered ($k = 2$--4), 2:1 is therefore the only one whose stalling orbit respects the limit; the 5:2 stalling orbit ($q = 0.28$~AU) returns to the Sun--Earth line only every two years, so a constellation would need roughly twice as many spacecraft.

The best orbit does not lie on the stall curve (Figure~\ref{fig:stall}), because the stall condition marks the threshold at which a spacecraft just stops relative to Earth, not the orbit that scores highest. O2 lies on the 2:1 line beyond the curve ($1 - e = 0.52$, below $Q^3 = 0.80$), where its aphelion angular speed is about 0.8 of Earth's. Rather than stopping at a point, the spacecraft briefly moves backward relative to Earth and traces a small loop near the Sun--Earth line, so it dwells longer in the target region, while its deeper perihelion adds lead. The score therefore peaks in aphelion beyond the stalling solution: the best orbit in each 0.05~AU aphelion bin scores 0.223~d at $Q \approx 0.90$~AU, 0.260~d at 0.93--0.95~AU and 0.143~d at 1.00~AU. Holding a spacecraft at a fixed point at 0.93~AU instead would require about 1.4~mm/s$^2$ of continuous outward acceleration, beyond solar-electric propulsion and current solar sails.

In summary, every search independently converged on the 2:1 family, which scores twice as high as any other family because its eccentric orbit nearly stops relative to Earth at aphelion and its half-year period returns this slow arc to the Sun--Earth line every year.

%% =====================================================================
\section{Mission Constraints: Propulsion, Distance From the Sun and Planetary Encounters}
\label{sec:constraints}
%% =====================================================================

The searches of Section~\ref{sec:orbits} imposed only a perihelion limit of 0.25~AU and no limit on the cost of reaching the orbit. A real mission faces further constraints, and we asked how much of the score each one costs. To answer this, we simply took, among the best orbits of each kind kept by the MAP-Elites search, the highest-scoring one that satisfies the constraint. We considered three constraints: the propulsion available to reach the orbit, which determines the class of spacecraft; the closest approach to the Sun, which sets the thermal environment; and planetary encounters during operations.

\subsection{Propulsion and Spacecraft Class}
\begin{figure}
\centering
\includegraphics[width=\textwidth]{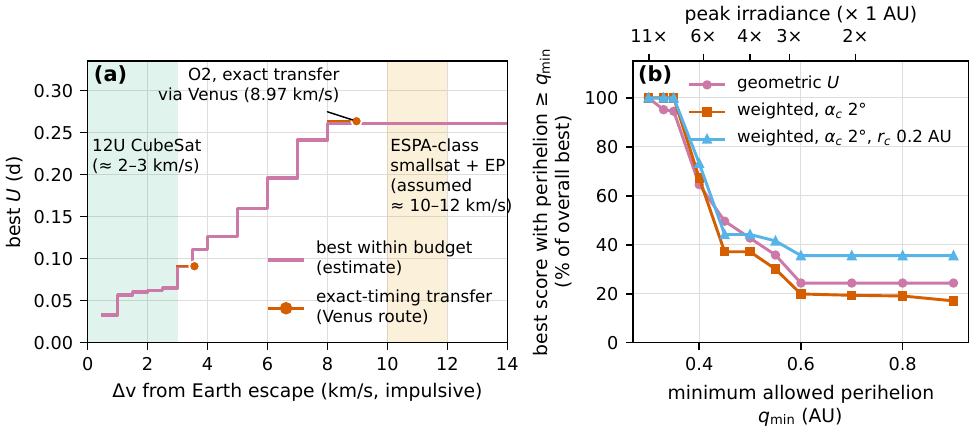}
\caption{How mission constraints limit the best single orbit, from the MAP-Elites archive. (a) Best score $U$ attainable with a given velocity change supplied by the spacecraft after Earth escape (impulsive estimate, 5-year horizon); dots: exact-timing transfers via Venus. Shaded bands: velocity change assumed for a 12U CubeSat (about 2--3~km/s) and for an ESPA-class smallsat with electric propulsion (EP; about 10--12~km/s); the labeled dot is the exact transfer to O2 via Venus (8.97~km/s). Below about 2~km/s the best orbits are near-1~AU loops; above 2.5~km/s, 2:1 orbits. (b) Best score among the 1,558 archived orbits whose closest approach to the Sun over 5 years is at least the value on the horizontal axis, as a percentage of the best score without this limit, for the geometric score $U$ and for the relevance-weighted score of Text S9 ($\alpha_c = 2^\circ$, with $r_c = \infty$ and 0.2~AU); the top axis gives the corresponding peak solar irradiance relative to 1~AU. A point at 0.40~AU and 65\%, for example, means that the best orbit never closer to the Sun than 0.40~AU scores 65\% of the overall best.}
\label{fig:tradeoffs}
\end{figure}

Figure~\ref{fig:tradeoffs}a shows the best score as a function of the velocity change that the spacecraft itself must supply after leaving Earth, a measure of how much propulsion it needs. Each step of the curve is the best orbit reachable within that budget; the shaded bands mark the budgets assumed for a 12U CubeSat with a small electric thruster (about 2--3~km/s) and for an ESPA-class smallsat with a Hall thruster (about 10--12~km/s). Below about 2~km/s the best orbits are near-1~AU loops with 3--6~h of lead, within reach of CubeSat-class propulsion. Above 2.5~km/s the 2:1 family wins, its eccentricity growing with the budget, and it reaches the highest score at about 8~km/s (8.97~km/s for an exact transfer via Venus; dots). Reaching the 2:1 orbit therefore requires a larger spacecraft with electric propulsion: a Venus flyby cannot supply this velocity change by itself, because it turns the spacecraft's velocity relative to Venus without increasing it, and with a chemical engine most of the launch mass would have to be propellant.

\subsection{Closest Approach to the Sun}
Figure~\ref{fig:tradeoffs}b answers a different question: how much of the score is lost if the orbit may not approach the Sun closer than a given distance. For each minimum perihelion on the horizontal axis, the curve gives the best score among the 1,558 archived orbits whose closest approach over 5 years stays at or beyond that distance, as a percentage of the best score without the limit; the top axis gives the corresponding peak solar irradiance. A point at 0.40~AU and 65\%, for example, means that the best orbit that never comes closer to the Sun than 0.40~AU scores 65\% of the best orbit overall. Because these are archived orbits rather than new searches constrained to each limit, the curves are lower bounds. Restricting the closest approach costs little down to 0.35~AU and much beyond 0.40~AU: the best orbit keeps 95\%, 65\%, 50\% and 24\% of the highest score for perihelia of at least 0.35, 0.40, 0.45 and 0.60~AU (Table~S4). The limit matters because of heating: at O2's perihelion of 0.33~AU the spacecraft receives 9.2 times the solar irradiance at 1~AU, less than the roughly 13 times for which Solar Orbiter was designed \citep{Muller2020}, but Solar Orbiter relies on a dedicated heat shield, and no low-cost spacecraft has yet operated this close to the Sun.

\subsection{Planetary Encounters}
Planetary encounters during operations help little. The best orbit with one Venus flyby scores 0.260~d against 0.252~d without flybys, that flyby being the incidental encounter of O2; orbits with several Venus flybys or with Mercury flybys score at most 0.093~d; and removing Venus, Mercury and Mars from the model changes the scores of the family-deflation winners by at most 0.1\% (Text S3). Nor did any orbit seeded near the Lagrange points of Venus or Mercury exploit co-orbital motion. Such points are used by the Seven Sisters concept \citep{Nykyri2023}, but because they move with Venus, which drifts relative to Earth with a synodic period of 1.6 years, they are aligned with the Sun--Earth line only intermittently, which a score based on continuity penalizes.

In summary, the propulsion available is the decisive constraint: the 2:1 orbit requires a smallsat with electric propulsion, whereas small propulsion budgets lead to near-1~AU loops. A perihelion limit up to about 0.35~AU costs little, and planetary encounters do not help.

%% =====================================================================
\section{Constellation Design, Deployment and Operations}
\label{sec:constellation}
%% =====================================================================

The rest of the paper concerns the 2:1 orbit O2. Turning this orbit into a monitoring mission required two further steps, each requiring dedicated computation. First, we computed a low-thrust transfer to each of 72 candidate positions along the orbit and chose four of them by evaluating every possible combination against coverage and transfer cost (Section~\ref{sec:selection}). Second, we simulated ten years of operations, with and without corrections, to determine what it costs to keep the four spacecraft in place (Section~\ref{sec:operations}). In both steps the orbit itself is fixed: only the positions of the spacecraft along it, their transfers and their corrections are chosen.

\subsection{Choosing and Delivering Four Spacecraft}
\label{sec:transfers}\label{sec:selection}
Constellation members are copies of O2 shifted in time. A member with phase shift $s$ follows the same path as the reference copy but $s$ days later, so it also reaches the Sun--Earth line $s$ days later each year. Because the orbit's geometry relative to Earth repeats every year, shifts from 0 to 360 days cover all possible positions; we sampled them every 5 days, giving 72 candidate copies, each propagated separately in the full model because the planets are elsewhere at the shifted epoch. Over four years, one copy covers the target region 34\% of the time, two 65\%, three 93\% and four 100\% (Text S5), so we designed a four-spacecraft constellation.

The copies differ in how costly they are to reach. For each copy we computed the low-thrust transfer that delivers the most mass, with the spacecraft and launch assumptions of Section~\ref{sec:mission-methods}. Reaching O2 requires about 9~km/s of velocity change after Earth escape (Section~\ref{sec:constraints}), part of which the Venus flyby supplies without propellant. How much it supplies depends on where Venus is when the spacecraft departs, which differs from copy to copy, so a phase that is good for coverage may be expensive to reach. We measure this cost by the mass with which a spacecraft arrives on its copy. We adopted a wet mass of 225~kg at Earth escape, the lightest among the values tested (200--250~kg) at which all four members chosen below arrive with the assumed required mass of 134.0~kg (Text S4). At this wet mass, 70 of the 72 copies arrive before the assumed start of operations on 2035-04-17.

Choosing four of these copies is a problem with two competing criteria. The first is \emph{coverage}, the fraction of time with at least one spacecraft in the target region; because the target region is the union of the single-speed regions, we call it union-region coverage where the distinction matters (Section~\ref{sec:forecast}). Members arrive at different dates, so we count coverage over the four years after the last arrival. The second is cost, measured by the lowest arrival mass among the four members: the spacecraft are identical, so the member hardest to deliver sets the design. We also record the \emph{margin} $g_i = h - d_i$, where $d_i$ is the angular distance of spacecraft $i$ from the nearest hit arc, which measures how far inside the region a spacecraft is; the constellation margin $G = \max_i g_i$ is that of the best-placed spacecraft, and a small minimum of $G$ indicates coverage that small errors could interrupt.

\begin{figure}
\centering
\includegraphics[width=\textwidth]{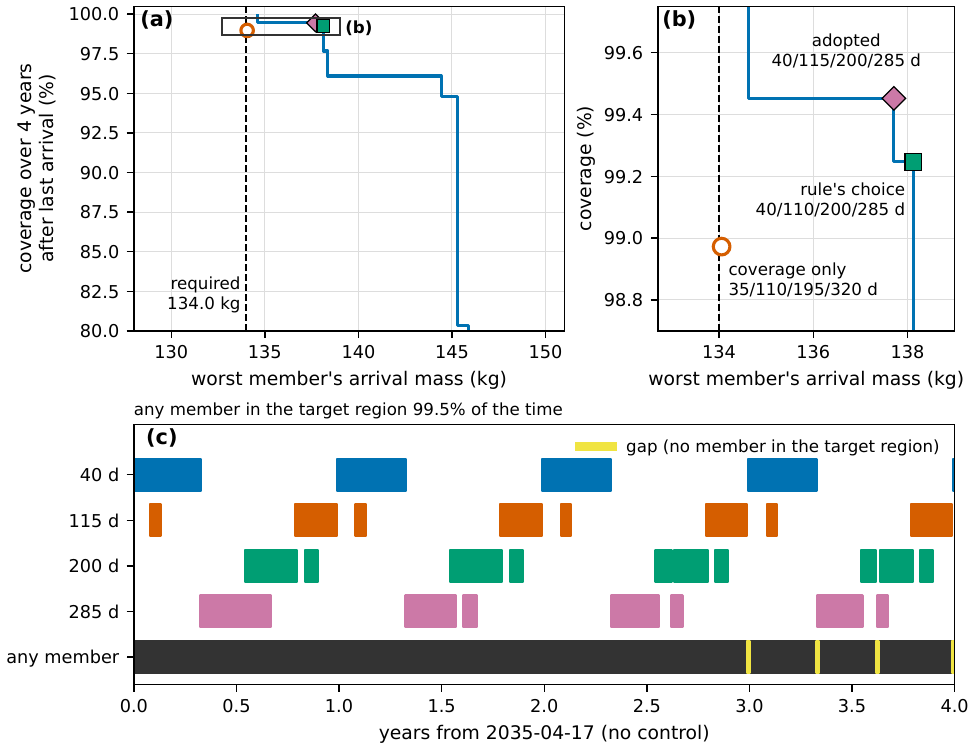}
\caption{Choosing the four spacecraft. (a) Trade-off between coverage and transfer cost for the 916,895 sets of four reachable copies of O2 at 225~kg wet mass: for each value of the lowest arrival mass among a set's members, the highest union-region coverage over the four years after the set's last arrival. The dashed line is the required arrival mass (134.0~kg), and the box marks the region enlarged in (b). (b) Enlargement showing the adopted set (diamond; phase shifts 40, 115, 200 and 285~d), the set that covers at least 99\% of the time and whose hardest-to-deliver member arrives with the most mass (square; 40, 110, 200 and 285~d), and a set chosen greedily for coverage alone, without regard to transfer cost (circle; 35, 110, 195 and 320~d). (c) Intervals in the target region for each member of the adopted constellation and for any member, over the first four years from 2035-04-17 without control; yellow marks the gaps. Coverage in (a) and (b) is evaluated on the selection grid in 4-day steps (99.45\% for the adopted set), and in (c) by full-model propagation (99.5\%). Transfer trajectories are shown in Figure~S2 and ten years of operations in Movie~S1.}
\label{fig:constellation}
\end{figure}

There are 916,895 ways to choose four of the 70 reachable copies, few enough to evaluate every one. Figure~\ref{fig:constellation} summarizes the result. Panel (a) plots, for each set, its coverage against its lowest arrival mass; the sets for which no other set offers both higher coverage and a higher lowest arrival mass form a trade-off front. Panel (b) enlarges the part of the front with the highest coverage, and panel (c) shows, for the adopted design, when each member is in the target region. The highest coverage, 99.93\%, comes with a lowest arrival mass of 134.6~kg, just above the required 134.0~kg (dashed line), which leaves almost no margin. Giving up a little coverage buys mass: among the sets that cover at least 99\% of the time, the one whose hardest-to-deliver member arrives with the most mass has phase shifts of 40, 110, 200 and 285~d (99.25\%, 138.1~kg; square in Figure~\ref{fig:constellation}b). We adopted a set close to it on the front, 40, 115, 200 and 285~d (99.45\%, 137.7~kg; diamond), which gains 0.2 percentage points of coverage for 0.4~kg. It is a high-coverage design on the trade-off front, not a unique optimum.

Table~\ref{tab:members} summarizes the transfers of the adopted design, which serves as the reference constellation for the rest of the paper. The four spacecraft depart separately between February 2031 and June 2034, each makes one Venus flyby, and they cruise for 0.9--2.0 years, so that the constellation is complete on 2035-04-17 (Figure~S2). They arrive with 137.5--156.0~kg, 3.5--22.0~kg above the required 134.0~kg; member 115, with the smallest margin, is the binding member. Figure~\ref{fig:constellation}c shows how the members take turns over the first four years without corrections. Each is in the target region once or twice a year, in the order 40, 285, 200 and 115. The region is left uncovered only by four gaps of 1--2.5~days, from the end of the third year on, so the four spacecraft cover it 99.5\% of the time. With phase-keeping (Section~\ref{sec:operations}) they cover it in every year of ten. The coverage relies on tight handovers: at the tightest ones the margin is only 0.126$^\circ$, and consecutive members overlap there by about 23~h; two or more members are inside 25.5\% of the time. It also depends strongly on the tolerance $h$: the design covers 52\% of the time at $h = \pm2^\circ$ and 100\% at $\pm10^\circ$ over the first four years (Table~S8).

\begin{table}
\caption{Adopted constellation and transfers. All members: 225~kg wet mass at escape, escape rideshare with up to 1~km/s excess speed, 60~mN Hall thruster at 1~AU (90~mN cap), specific impulse 1800~s, one unpowered Venus flyby. Phase shift: days by which the member trails the reference copy of O2. Arrival masses from the full-ephemeris continuous-thrust verification; margin over the required arrival mass of 134.0~kg (120~kg dry mass; Text S4). Departure and flyby dates and altitudes are in Table~S6.}
\label{tab:members}
\centering
\begin{tabular}{cccc}
\toprule
Phase shift (d) & Transfer duration (yr) & Arrival mass (kg) & Margin (kg) \\
\midrule
40  & 1.8 & 156.0 & 22.0 \\
115 & 0.9 & 137.5 & 3.5 \\
200 & 2.0 & 150.0 & 16.0 \\
285 & 0.9 & 144.9 & 10.9 \\
\bottomrule
\end{tabular}
\end{table}

\subsection{Long-Term Phase-Keeping and Robustness}
\label{sec:operations}
A constellation that covers the target region when its last member arrives will not necessarily continue to do so. Coverage depends on each member returning to the Sun--Earth line at the right time, and the region is only $\pm5^\circ$ wide, so slow drifts accumulate into gaps at the handovers. To measure this, we simulated the ten years of operations from 2035-04-17 to 2045-04-17 twice: once without any corrections, to see how fast coverage decays, and once with phase-keeping, including the Monte Carlo analysis of Section~\ref{sec:mission-methods} to estimate its propellant cost under realistic errors.

\begin{figure}
\centering
\includegraphics[width=\textwidth]{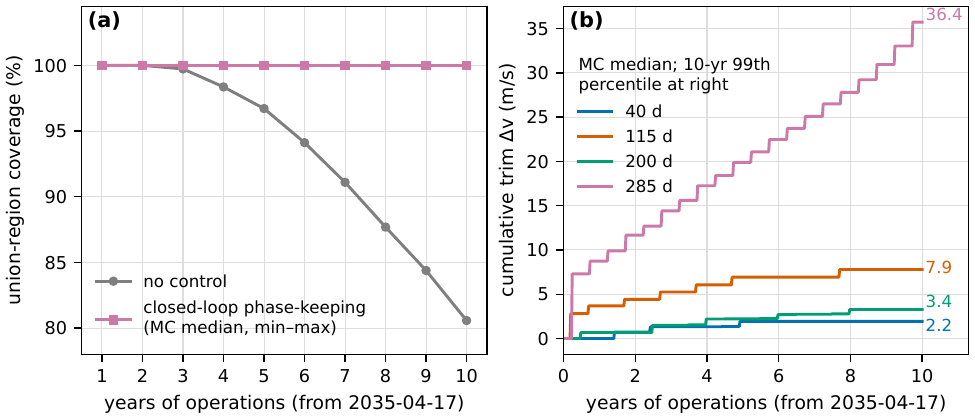}
\caption{Long-term operations, 2035-04-17 to 2045-04-17. (a) Union-region coverage per year without control and with closed-loop phase-keeping (Monte Carlo, 128 cases per member); with phase-keeping every case covers 100\% of every year, so the min--max band coincides with the median. (b) Cumulative phase-keeping $\Delta v$ per member, closed-loop Monte Carlo without station-keeping: median, with the ten-year 99th percentiles written at right (the band to the 99th percentile is narrower than the line). A comparison of strategies is in Figure~S4.}
\label{fig:operations}
\end{figure}

Without corrections, each member's phase drifts by 0.3--1$^\circ$ per year at an accelerating rate, by about 8$^\circ$ (member 285) and 4.5$^\circ$ (member 115) in ten years, while the members remain at the 2:1 commensurability. This slow effect of planetary perturbations is the analog of longitude drift in geostationary orbit; radiation pressure barely affects it. Because the target region is narrow, uncontrolled coverage stays near 100\% for three years and falls to 80.6\% in year ten (93.3\% over ten years; Figure~\ref{fig:operations}a).

With phase-keeping, the constellation covers the target region throughout the ten years in every simulated case, even when a member is counted as inside only if all of its simulated cases are. The cost is small because each burn is re-planned from the spacecraft's measured position, so errors in one orbit are corrected at the next. Three members need only a few m/s over ten years; member 285, whose phase drifts fastest, needs most, 36.4~m/s at the 99th percentile (Figure~\ref{fig:operations}b). Holding each spacecraft on its planned trajectory instead, as conventional station-keeping does, does not stop the phase drift and costs more (Text S6). The result is robust: with much larger navigation errors, biased burns, a year without any burns or larger solar arrays, no case lost coverage, and the largest requirement remained about 41~m/s (Text S6, Table~S9).

In summary, four spacecraft on O2 can be delivered with electric propulsion and one Venus flyby each, under the assumptions of an escape rideshare and a 120-kg dry mass, and kept in place for ten years with a phase-keeping budget of approximately 41~m/s per spacecraft at the 99th percentile under the tested conditions; this is not an absolute upper bound.

\section{Space Weather Performance}
\label{sec:forecast}

So far, the constellation has been judged by the same simple measures that guided the search: whether a spacecraft is inside the target region, and how much warning it would give for solar wind at a single, typical speed. A forecaster needs to know more. For each event, the questions are whether a spacecraft is in the right place for an event of that particular speed, how many hours of warning it provides, and whether the solar wind it measures will still look the same when it reaches Earth. We answer them in two ways. First, we compare the constellation statistically with ESA's HENON mission, the DRO monitor selected to fly, and with a constellation on HENON's orbit large enough to match the continuity of our design (Section~\ref{sec:dro}). Second, we replay real CMEs simulated with NOAA's operational WSA-Enlil model and compare when each monitor would have seen them (Section~\ref{sec:cmecases}).

The first of these questions is not answered by the target region itself, which merges the regions for all speeds. Slow and fast wind need slightly different positions, so during a handover the departing spacecraft may still serve slow wind while the arriving one already serves fast wind: the merged region stays covered, yet an event of a given speed may find no spacecraft in the right place. We therefore treat each speed separately. For a given speed $v$, the \emph{single-speed coverage} $C(v)$ is the fraction of time that at least one spacecraft is in the region for that speed, $A(v)$, and the \emph{speed-consistent lead} is the warning given by the best-placed of those spacecraft,

\begin{equation}
L(t,v) = \max_{i:\,\mathbf{x}_i(t)\in A(v)} \frac{r_E(t)-r_i(t)}{v},
\label{eq:lead}
\end{equation}
which is zero when no spacecraft is in $A(v)$. Weighting these by the hourly ACE SWEPAM real-time speeds from 2009-12 to 2024-12 (103,521 hours, median 393~km/s) gives the expected coverage and lead for all solar wind; weighting by the mean speeds of the 644 near-Earth interplanetary CMEs (ICMEs) from 1996-05 to 2026-07 in the Richardson and Cane list \citep{RichardsonCane2010,RichardsonCane2024} (median 440~km/s) gives them for transients.

\subsection{Comparison With HENON}
\label{sec:coverage}\label{sec:dro}
\begin{figure}
\centering
\includegraphics[width=\textwidth]{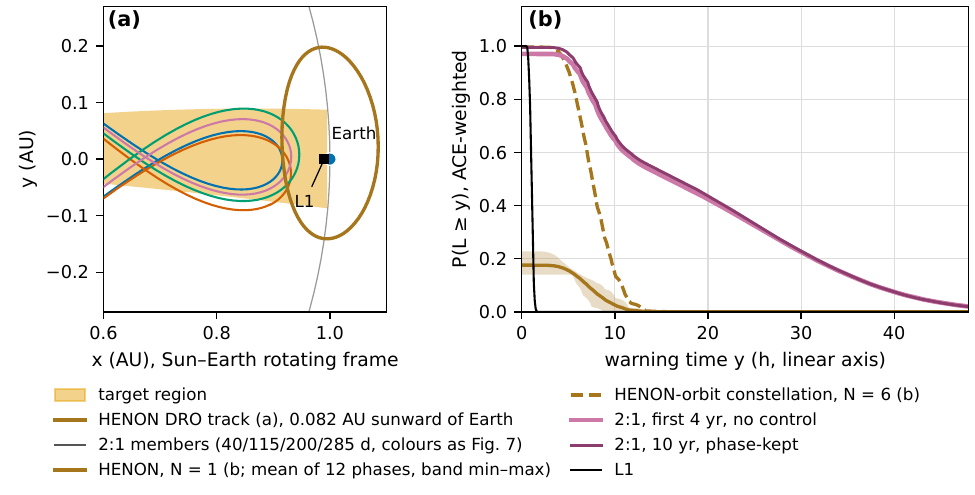}
\caption{Comparison with HENON. (a) The HENON orbit, a DRO 0.082~AU sunward of Earth at its closest, and the four members of the 2:1 constellation over one year in the Sun--Earth rotating frame, with the target region shaded. (b) Fraction of time with speed-consistent lead at least $y$, weighted by the observed all-wind speed distribution (time without coverage counted as zero), for an L1 monitor, HENON as planned (mean over 12 positions on its orbit, with the range shaded), six spacecraft on HENON's orbit, and the 2:1 design without control (first four years) and with phase-keeping (ten years). Fixed-speed distributions and the stability of the HENON orbit are in Figure~S6.}
\label{fig:dro}
\end{figure}

HENON is a 29-kg, 12U CubeSat that ESA plans to launch in spring 2027 and to move, with its own electric propulsion, to a Sun--Earth DRO whose sunward point lies about 0.082~AU (12.3 million km) from Earth \citep{Cicalo2025}. This is, to within 0.002~AU, the sunward crossing of a DRO that we constructed as a periodic orbit of the planar Sun--(Earth+Moon) circular restricted three-body problem, and we use that orbit as the HENON orbit. Propagated for ten years in the full model without corrections, it stays between 0.08 and 0.20~AU from Earth (Text S7). We evaluate it in two forms, with the same metrics and time windows as the 2:1 design (Table~\ref{tab:arch}, Figure~\ref{fig:dro}). The first is HENON as planned, a single spacecraft; because its position on the DRO at arrival has not been published, we average over 12 positions. The second is a constellation on HENON's orbit with enough spacecraft to match the continuity of our design: six spacecraft, equally spaced in time, cover the target region 99.7\% of the time over ten years, whereas five cover 87\%.

A single HENON spacecraft is in place 18\% of the time (14--23\%, depending on its position on the orbit): it passes the sunward side of Earth about once a year, for about two months, and gives an average of 7.8~h of lead while in place. This is the ballistic travel time from the spacecraft to Earth at the observed solar-wind speeds; ESA quotes up to 3--6~h for HENON. Six spacecraft make HENON's orbit as continuous as the 2:1 design (99.7\% against 99.5\%), but they cannot lengthen its lead, which is set by the orbit's distance from Earth: their mean lead is 7.7~h, and it never reaches 24~h. The four-spacecraft 2:1 constellation gives 19.7~h, about 2.5 times as much, and at least 24~h of lead 35\% of the time. The HENON orbit's advantages are that it needs no corrections and avoids the 0.33-AU perihelion.

Over ten years with phase-keeping, the 2:1 constellation has a spacecraft in place 99.5\% of the time for the observed distribution of all solar-wind speeds and 99.7\% for ICME speeds, with a median lead of 15.5~h at 450~km/s against 56~min from L1 (Text S7, Table~S12). The few remaining gaps occur when one spacecraft hands over to the next: for a few hours neither is quite inside the region for that speed. Because the geometry repeats every year, these gaps recur at the same one or two handovers each year; at 450~km/s the longest lasts 19~h. Measured in Earth-arrival time instead, such a gap can grow, because the incoming spacecraft, farther from Earth, samples plasma that arrives later than the last plasma sampled by the outgoing one: at the hardest handover a 19-h observation gap becomes a 45-h gap in the plasma reaching Earth (Text S7, Figure~S7). Continuous geometric coverage therefore does not guarantee continuous advance warning.

In summary, matching the 2:1 design's continuity on HENON's orbit takes six spacecraft instead of four, and even then gives about 40\% of the lead.

\begin{table}
\caption{HENON and the 2:1 design evaluated with the same criteria: speed-consistent metrics weighted by the ACE all-wind speed distribution, target region with $h = \pm5^\circ$. Windows: first four years from 2035-04-17 for HENON as planned and for the uncontrolled 2:1 design; ten years for the six-spacecraft HENON-orbit constellation and the phase-kept 2:1 design. Mean lead is over the time a spacecraft is in place; the fractions with $L \ge 6$ and 24~h count time without coverage as zero. HENON as planned: mean over 12 positions on the orbit, with the range in parentheses. The L1 row assumes a monitor 1.5 million km from Earth. $^a$Phase-keeping budget per spacecraft over ten years, 99th percentile under the tested conditions.}
\label{tab:arch}
\centering
\small
\begin{tabular}{lcccccc}
\toprule
Architecture & $N$ & Coverage & Mean lead (h) & $L \ge 6$~h & $L \ge 24$~h & Corrections \\
\midrule
L1 monitor & 1 & 100\% & 1.05 & 0 & 0 & halo keeping \\
HENON, as planned & 1 & 17.6\% (14--23\%) & 7.8 (5.8--9.6) & 13.2\% & 0 & none needed \\
HENON orbit, 10~yr & 6 & 99.7\% & 7.7 & 76.8\% & 0 & none needed \\
2:1, no control & 4 & 97.1\% & 19.7 & 90.5\% & 34.5\% & -- \\
2:1, phase-kept, 10~yr & 4 & 99.5\% & 19.7 & 92.9\% & 35.3\% & $\approx$41 m/s$^a$ \\
\bottomrule
\end{tabular}
\end{table}

\subsection{Case Studies: Simulated CMEs}
\label{sec:cmecases}
Statistics describe how often a monitor is in place, but not what a forecaster would see when a particular CME arrives. We therefore replayed four Earth-directed CMEs from 2024--2026 simulated by NOAA's operational WSA-Enlil model, which couples a semi-empirical model of the corona to a magnetohydrodynamic model of the inner heliosphere and represents each CME as a cone-shaped pulse \citep{Parsons2011}. For each event we used the first operational run that included the CME, the run a forecaster would actually have had. The events span a range of speeds (343--1669~km/s) and geometries: two head-on CMEs, a flank hit with the CME centred 28$^\circ$ east of the Sun--Earth line, and one directed 21$^\circ$ south (Table~\ref{tab:cme}). Because the events are in the past, we placed both constellations as they would be on the same day of the year in 2037, which is possible because their geometry relative to Earth repeats every year, and sampled the simulated solar wind along each monitor's path. The lead is the time between the CME's arrival at a monitor and at Earth, both marked by the model's CME tracer (Text S8).

\begin{figure}
\centering
\includegraphics[width=\textwidth]{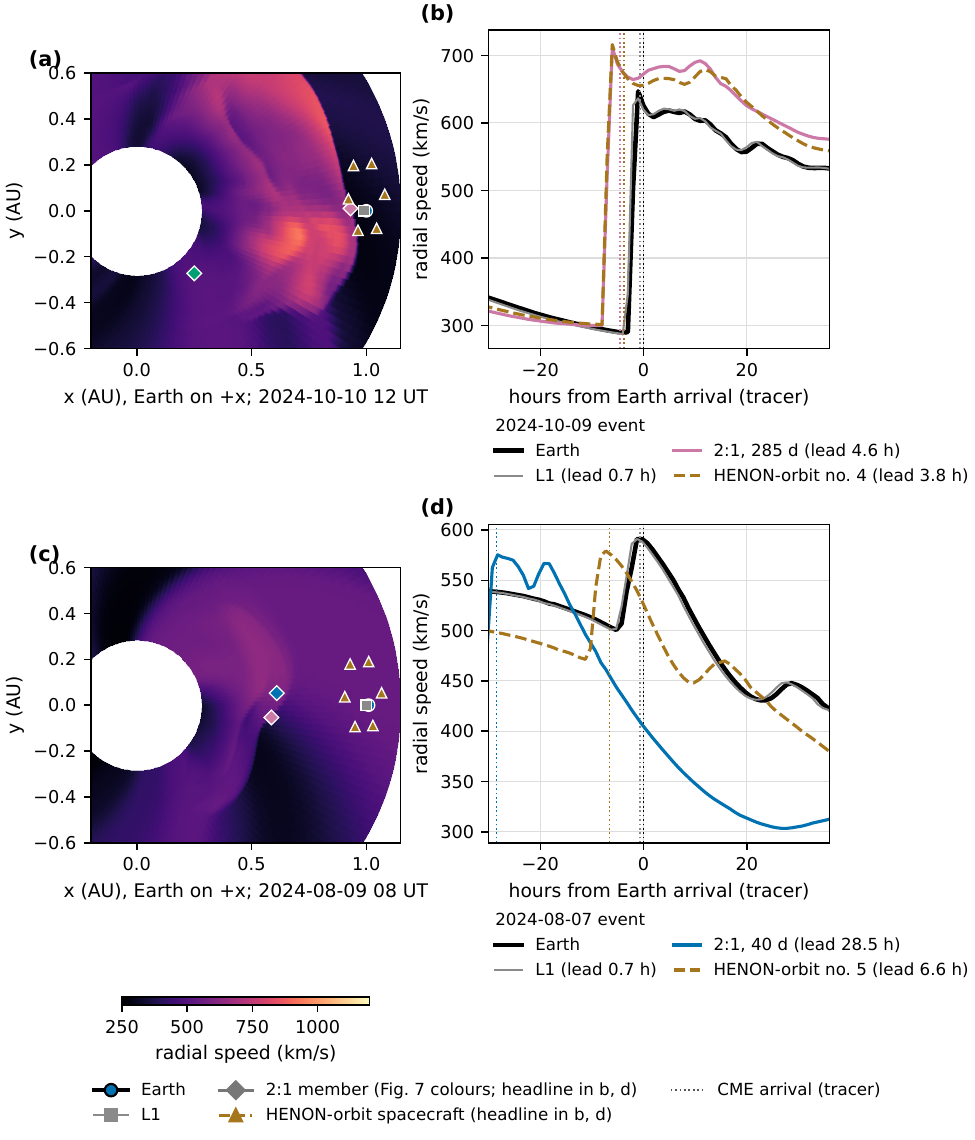}
\caption{Two simulated CMEs, replayed with both constellations placed as on the same day of the year in 2037. (a, c) Radial solar-wind speed from the operational WSA-Enlil run in the ecliptic plane, Earth on the $+x$ axis, when the CME reaches the first monitor, with Earth, L1, the four 2:1 spacecraft (colours as in Figure~\ref{fig:constellation}) and the six HENON-orbit spacecraft (triangles). (b, d) Radial speed against time from the CME's arrival at Earth, at Earth, at L1, and at the covering spacecraft of each constellation; dotted lines mark each monitor's arrival time, and the legend gives the lead. (a, b) The fast CME of 2024-10-09; (c, d) the CME of 2024-08-07, at a handover of the 2:1 design. All four events are shown in Figure~S8.}
\label{fig:cmecases}
\end{figure}

In all four events, at least one spacecraft of each constellation was inside the target region when the CME reached Earth, and it detected the CME before Earth did. The 2:1 constellation gave 4.6--28.5~h of warning, the HENON-orbit constellation 1.8--9.6~h and L1 0.7--1.3~h (Table~\ref{tab:cme}, Figure~\ref{fig:cmecases}). The advantage of the 2:1 design depends on where its covering spacecraft happens to be. For the fast CME of 2024-10-09 (1669~km/s), that spacecraft was near aphelion, 0.93~AU from the Sun, and gave 4.6~h against 3.8~h from HENON's orbit. For the medium-speed head-on CME of 2024-08-07 and the slow CME of 2026-04-30, the covering spacecraft were 0.61--0.82~AU from the Sun and gave 23--29~h, two to four times the warning from HENON's orbit. For the flank hit, the 2:1 design gave 15.8~h against 1.8~h.

The solar wind that the covering spacecraft measured resembled what reached Earth. Their speed time series correlate with Earth's at 0.93--0.99, once shifted by the best-fitting delay, and their peak speeds agree with Earth's within 10\%. Densities are higher closer to the Sun, 1.2--4.3 times Earth's at the 2:1 spacecraft and 1.1--1.4 times at HENON's orbit, as expected for plasma that expands on its way out. The 2024-08-07 event fell at a handover of the 2:1 design: a 4-h gap in coverage at the CME's speed opened 11~h after the CME reached Earth, once it had passed the 2:1 spacecraft. A CME passing during those four hours would have been missed by the 2:1 design at that speed.

In summary, for real CMEs the 2:1 constellation would have given several hours to more than a day of warning where HENON's orbit gives a few hours and L1 less than one, with the smallest gain for the fastest CME.

\begin{table}
\caption{Lead time for four CMEs simulated by the operational WSA-Enlil model, with both constellations placed as on the same day of the year in 2037. Lead: time between the CME's arrival at the monitor and at Earth (model CME tracer). For each constellation the lead is that of the spacecraft inside the target region when the CME reached Earth; for the 2:1 design its phase shift is given in parentheses. CME speed: the cone speed at 21.5 solar radii in the first operational run that included the CME.}
\label{tab:cme}
\centering
\small
\begin{tabular}{lccccc}
\toprule
CME & Speed (km/s) & Geometry & \multicolumn{3}{c}{Lead (h)} \\
 & & & L1 & HENON orbit & 2:1 \\
\midrule
2024-08-07 & 620 & head-on, at a 2:1 handover & 0.7 & 6.6 & 28.5 (40~d) \\
2024-10-09 & 1669 & near head-on & 0.7 & 3.8 & 4.6 (285~d) \\
2025-11-05 & 946 & flank, 28$^\circ$ east & 0.8 & 1.8 & 15.8 (200~d) \\
2026-04-30 & 343 & 21$^\circ$ south & 1.3 & 9.6 & 23.2 (40~d) \\
\bottomrule
\end{tabular}
\end{table}

\subsection{Limitations}
\label{sec:limitations}
The main open question is how much a measurement far upstream is worth. Our analysis treats every measurement inside the target region as equally useful, but solar-wind structures evolve on their way to Earth: magnetic-field components inside CME ejecta stay coherent over only about 0.06--0.12~AU in longitude \citep{Lugaz2018}, and spacecraft within 0.2~AU and 10$^\circ$ of each other can see noticeably different ejecta \citep{Regnault2023}. If measurements are discounted with distance from Earth, the 2:1 family stays the best single orbit unless the solar wind changes substantially within about 0.05~AU of radial travel, in which case an orbit that stays near Earth, such as a DRO, is preferable (Text S9). The CME replays support the geometric picture for speed and density but cannot test the magnetic field, so these decorrelation scales still need calibrating against multi-spacecraft observations.

The lead times are ballistic estimates for radial, constant-speed wind, weighted by observed speed distributions. The search finds the highest-scoring orbits it encountered, not a proven global optimum. Deployment rests on an escape rideshare and a 120-kg dry mass; thrust duty cycle, flyby dispersion and the thermal design at 0.33~AU are not modeled (Text S4). Finally, the covering spacecraft is within 5$^\circ$ of the Sun as seen from Earth about a quarter of the time, where solar radio noise degrades the link, so real-time downlink needs dedicated design (Text S7).

%% =====================================================================

\section{Conclusions}
\label{sec:conclusions}

This work treats the design of a solar-wind monitoring constellation as an optimization problem. Instead of choosing an orbit in advance, we defined what makes a trajectory valuable for space weather: the time it spends where it samples plasma that will later reach Earth, weighted by the warning that measurement gives. We then searched the space of possible trajectories with evolutionary algorithms, which can explore a landscape with many competing optima without being told which orbit families to consider. A differentiable full-ephemeris propagator made this practical: it evaluated tens of millions of trajectories on graphics processors and supplied exact derivatives to fine-tune the best ones.

Every search arrived at the same answer: eccentric orbits that complete two revolutions for each of Earth's. Near aphelion such an orbit almost keeps pace with Earth, so it lingers upstream for weeks, and the 2:1 commensurability brings it back to the same place every year. Four spacecraft on this orbit, each delivered with electric propulsion and one Venus flyby, keep a monitor in place almost all the time and give about 15 hours of warning at typical solar-wind speeds, against less than an hour from L1. With a smaller propulsion budget the search instead favors loops near 1~AU, such as the distant retrograde orbit that ESA's HENON mission will fly.

We compared the warning from the 2:1 constellation with that of a hypothetical HENON-like constellation of six spacecraft on HENON's orbit, enough to match the continuity of our design, by replaying four real CMEs simulated with NOAA's operational WSA-Enlil model. The 2:1 constellation would have warned of each CME several hours to more than a day before it reached Earth, the HENON-like constellation a few hours before, and L1 less than one hour before. Over the full mission the picture is the same: the HENON-like constellation closes its coverage gaps but stays close to Earth, and gives about two and a half times less warning on average.

How closely solar wind measured far upstream matches what later reaches Earth, above all in its magnetic field, remains an open question. Some loss of fidelity is the price of a longer lead, but it is the lead that makes a warning actionable. Our score can be replaced by any other definition of forecasting value, for instance one calibrated against forecast skill, and the same search will return the orbits that best serve it. This study is therefore a proof of principle rather than a mission concept: constellations of space-weather monitors can be designed by optimization, once forecasters define what makes a measurement valuable.

\section*{Use of AI Tools}
Generative AI tools were used in this study. An AI coding agent implemented the software and ran the numerical experiments under the authors' direction, and an AI assistant drafted parts of this manuscript. The scientific objectives, physical assumptions, optimization criteria and interpretation were set by the authors. The implementation was checked by the validation tests of Text S1, comparisons with analytical solutions, convergence studies, and an independent reproduction of the final trajectories and coverage. The authors take full responsibility for the content. The software and simulation outputs are archived for independent verification (Open Research).

%% =====================================================================
%\section*{Open Research}
%% =====================================================================
%\pihold{confirm wording and DOI; the archive must be available at submission} The software used in this study (JAX propagator, searches, transfer, coverage and keeping scripts) and the outputs needed to reproduce every figure and table without re-running the searches (reference-orbit states, constellation trajectories, coverage intervals, transfer solutions, Monte Carlo summaries and figure data) are archived on Zenodo \pihold{DOI}. The JPL DE440 ephemeris is available from the NASA Navigation and Ancillary Information Facility (\url{https://naif.jpl.nasa.gov/pub/naif/generic_kernels/spk/planets/}). The Richardson and Cane ICME list is available at \url{https://doi.org/10.7910/DVN/C2MHTH}. ACE SWEPAM data are available from the ACE Science Center \pihold{give the exact source and version of the real-time hourly speeds used}. JAX \citep{Bradbury2018} and diffrax \citep{Kidger2021} are open-source software.

%\section*{Acknowledgments}
%\pihold{funding statement}

\bibliography{references}

%% =====================================================================
%% Figures, in order of first citation (files from bundle 9).
%% =====================================================================

\newpage

\end{document}